\documentclass[letterpaper,10pt,journal]{IEEEtran}
\usepackage[T1]{fontenc}
\usepackage{amsmath,amssymb,booktabs,array,graphicx,cite,microtype}
\usepackage[hidelinks]{hyperref}
\usepackage{orcidlink}
\usepackage{xcolor}

\hypersetup{pdftitle={RESQALE: Reducing Bit Precision in Superconducting Qubit Readout},pdfauthor={Maxwell Phillips, Chaithanya Naik Mude, Swamit Tannu}}
\newcommand{\ns}[1]{#1\,ns}
\newcommand{\cf}{\ensuremath{\lvert F_{ij}\rvert}}
\title{RESQALE: Reducing Bit Precision \\in Superconducting Qubit Readout}
\author{%
Maxwell Phillips \orcidlink{0009-0003-5719-5523}, %
Chaithanya Naik Mude \orcidlink{0009-0002-0531-3551}, and 
Swamit Tannu \orcidlink{0000-0003-4479-7413}%
\thanks{The authors are with the Department of Computer Sciences, University of Wisconsin--Madison, Madison, WI 53706, USA (mphillips@cs.wisc.edu, cmude@wisc.edu, swamit@cs.wisc.edu).}%
}
\begin{document}
\makeatletter
\IEEEaftertitletext{}
\makeatother
\maketitle

\begin{abstract}
Frequency-division multiplexing lets superconducting qubits
share a readout line. The controller must separate the qubit
tones in every sample, yet it classifies each qubit only once
per readout. In our five-qubit reference design, demodulation
requires about 15$\times$ as many multiplications as the five
neural networks combined for a 1000\,ns readout.
We ask, how many bits per sample does the controller need?
Since the classifier draws evidence from an entire trace
of noisy samples, readout is tolerant to small errors in individual samples. 
RESQALE exploits this property to reduce bit precision throughout the readout pipeline, 
from digitization and demodulation to filtering and classification.

Compared with 14-bit ADCs and floating-point processing,
RESQALE uses 6-bit ADCs to cut the data rate by 57\%,
replaces general multiplications in digital demodulation with bit-wise operations, 
and reduces combined storage for filter
coefficients and network weights by up to 73\%.
Replaying experimental five-qubit recordings~\cite{dnn}, 
we find classification accuracy
reduces by only 0.14 percentage points at 1000\,ns and by
0.31 percentage points at 250\,ns. 

\end{abstract}

\section{Introduction}
\label{sec:intro}

At scale, quantum error correction requires the controller
to read out thousands of check qubits in parallel~\cite{below}.
In superconducting systems, cables connect qubits operating
at millikelvin temperatures to controllers at higher temperatures.
Each cable occupies space and conducts heat into the refrigerator,
whose cooling capacity is limited~\cite{dirac}. To reduce wiring,
superconducting processors use frequency-division multiplexing (FDM).
Several qubits share a readout feedline, with each qubit's state
encoded in the amplitude and phase of a distinct microwave tone~\cite{dnn}.

Multiplexing saves wiring but makes controller design complex.
Analog-to-digital converters (ADCs) digitize the combined
signal, and digital demodulation separates the tones.
Each additional qubit requires the controller to demodulate
every sample at one more frequency, while its classifier
runs just once per readout. In our five-qubit reference
design~\cite{herq,dac3}, demodulation requires about
15$\times$ as many multiplications as all five neural
networks (NNs) combined for a 1000\,ns readout. Quantizing
just the NNs~\cite{klinq,qnn} leaves this cost unchanged.

DIRAC~\cite{dirac} addresses this cost by moving demodulation
ahead of digitization. Its digital baseline uses 10-bit ADCs
to sample the combined signal at 500\,MSa/s. DIRAC instead
separates the tones in the analog domain and digitizes only
the average response of each qubit every 50\,ns. This saves
energy by eliminating high-speed ADCs but requires a dedicated
analog demodulator for each qubit. Designing and deploying 
these circuits at scale in cryogenic environments remains challenging.

\textit{Can we retain the flexibility of digital demodulation while
reducing its cost?} RESQALE starts with a simple observation:
the controller must sample fast enough to capture all the readout tones, 
but need not represent each sample with high precision. 
Each state decision combines information from many noisy samples, 
allowing small quantization errors to partially cancel. 
This enables quantizing each stage of the readout pipeline while 
retaining the original sample rate and digital programmability.

\begin{figure}[t]
\centering
\includegraphics[width=0.9\columnwidth]{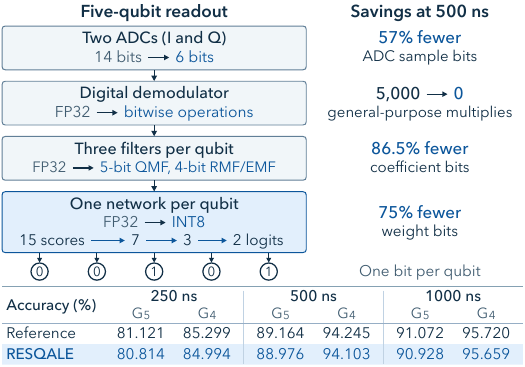}
\caption{%
RESQALE vs. reference~\cite{dac3}. 
We reduce complexity by quantizing each component of the dispersive readout pipeline.
}
\label{fig:overview}
\end{figure}

RESQALE reduces ADC precision from 14 to 6 bits, cutting
the raw data rate by 57\% (Fig.~\ref{fig:overview}).
Digital demodulation normally requires multiplying each
sample by sine and cosine coefficients. We reduce the
precision of these coefficients until bit shifts and sign
changes suffice, eliminating all general-purpose
multiplications in demodulation. We also reduce filter
coefficients to 4--5 bits and neural network weights to 
8-bit fixed-point (FxP), cutting their combined storage
by up to 73\%.

Our evaluations on recorded five-qubit traces~\cite{dnn}
show why retuning matters. At 1000\,ns, reducing ADC and
demodulator precision without retuning lowers five-qubit
geometric-mean accuracy $(G_5)$ by 0.93 percentage points (pp). 
Joint retuning and recalibration cut the loss to 0.14\,pp; 
quantizing filters and NNs costs <\,0.01\,pp more.
Shorter traces give the filters fewer samples to combine, 
so shorter readout is more sensitive to quantization. 
Crosstalk also varies with readout duration, 
so designers should check both metrics at each readout duration.

We can reduce ADC precision further to 4 bits, 
cutting the raw data rate by 71\% relative to 14 bits,
at an additional cost of 0.38--0.91\,pp in $G_5$ accuracy. 
Even at the 4-bit design, RESQALE matches or slightly exceeds DIRAC's 
reported four-qubit geometric-mean accuracy ($G_4$, excluding Q2 as in \cite{herq}) 
at 500 and \ns{1000}~\cite[Sec.~7.1]{dirac}.

\section{RESQALE: Why Readout Can Use Fewer Bits}
\label{sec:design}
First, we describe our reference design: 
a two-level-readout variant of the design from \cite{dac3}, 
and then RESQALE, our quantized design.
Figure~\ref{fig:overview} gives a high-level picture of both designs, 
from ADCs through qubit state classification.

\subsection{Reference Design}

\textbf{ADC.}
Two 14-bit ADCs sample the in-phase (I) and quadrature (Q)
components of the response at 500\,MSa/s each. Each I/Q pair
contains contributions from all five qubits. 

\vspace{0.03in}

\textbf{Demodulation.}
The five qubit tones rotate at different rates in the I/Q plane.
To isolate one tone, a digital mixer rotates the samples in
the opposite direction at that qubit's intermediate frequency (IF). For a phase
$\theta$, the FP32 mixer computes
\begin{equation}
 I'=I\cos\theta+Q\sin\theta,\qquad Q'=Q\cos\theta-I\sin\theta.
 \label{eq:mix}
\end{equation}
We average $I'$ and
$Q'$ in successive \ns{50} bins. The selected tone reinforces
itself while the other tones keep rotating and tend to cancel.
Repeating for each tone gives five I/Q traces.

\vspace{0.03in}

\textbf{Matched filters.}
A matched filter (MF) maximizes output signal-to-noise ratio (SNR) 
under additive white Gaussian noise using a single dot product with a learned template.

In qubit readout, an MF can weight state separation of I/Q traces differently over time. 
Simply averaging a trace weights all bins equally, but an MF emphasizes
bins with high separation and low noise. The template is learned from
training-set traces by measuring state separation and variance in each bin.

\vspace{0.03in}

\textbf{Detecting relaxations and excitations.}
A qubit that relaxes from 1 to 0 after two of ten readout bins may be misclassified as 0.
Excitations from 0 to 1 are less common, but can occur.
Thus, alongside the main qubit MF (QMF), our reference design uses 
the relaxation matched filter (RMF) introduced in~\cite{herq}
and the excitation matched filter (EMF) from \cite{dac3}.
Each type of MF applies separate I/Q weights per bin and 
accumulates products in FP32 to produce one score per qubit.
All three MFs see the same trace, but emphasize different parts of it:
at 500\,ns, Q3's reference RMF gives the third bin 6.0$\times$ 
the weight of the last bin, compared with 1.4$\times$ for the QMF.
We average the ratio of I/Q weight magnitudes over three random seeds.

\vspace{0.03in}

\textbf{Classification.}
In the ten-bin example, the QMF may favor $0$ while the RMF
suggests that the qubit started in $1$ and relaxed. The EMF
can flag a change from $0$ to $1$. A neural network learns 
when this evidence should change the state decision.

Following \cite{dac3},
scores from all qubits are distributed to all NNs (one NN per qubit).
For example: crosstalk from Q1 can shift Q3's scores. Q3's NN can 
use Q1's scores to distinguish this from an actual change in Q3's state.

We standardize all 15 scores from each shot using training
means and standard deviations. Each FP32 NN has two
hidden ReLU layers of seven and three units, respectively. 
The larger of two outputs determines the classified state.

Each NN learns the prepared state of its qubit.
We train the NNs with fixed MFs for up to 100 epochs.
From the best validation checkpoint, we jointly refine all
MFs and NNs for up to 120 epochs using binary cross-entropy.

\textbf{ Evaluation methodology.} 
We compare all designs using the first 250, 500, and 1000\,ns 
of the same 50\,000 five-qubit readout traces per state~\cite{dnn}.
For each of the 32 prepared states, 
we use 9750 traces for training, 5250 for validation, and 35\,000 for testing. 
Across all states: 312k training, 168k validation, and 1.12M test shots.
We use validation accuracy for early stopping and model selection. 

\begin{table*}[!t]
\centering
\color{black}
\caption{Geometric mean classification accuracy for all five
qubits ($G_5$) and excluding Q2 ($G_4$).
Bold settings mark design changes.\\
}
\label{tab:stages}
\footnotesize
\definecolor{raRef}{HTML}{E9EEF3}
\definecolor{raA}{HTML}{D4F1E9}
\definecolor{raB}{HTML}{CDE3F6}
\definecolor{raC}{HTML}{FCE5BD}
\definecolor{raD}{HTML}{F5BA9D}
\setlength{\tabcolsep}{1.7pt}
\setlength{\fboxsep}{0pt}
\renewcommand{\arraystretch}{1.14}
\newcommand{\raScore}[2]{\colorbox{ra#1}{\makebox[4.34em]{\rule[-.32em]{0pt}{1.19em}#2}}}
\newcommand{\raKey}[2]{\colorbox{ra#1}{\rule{1.25em}{0pt}\rule{0pt}{.8em}}\,#2}
\begin{tabular*}{\linewidth}{@{\extracolsep{\fill}}lccccccc@{\extracolsep{0pt}\hskip 1.8pt}c@{\extracolsep{\fill}\hskip 5pt}c@{\extracolsep{0pt}\hskip 1.8pt}c@{\extracolsep{\fill}\hskip 5pt}c@{\extracolsep{0pt}\hskip 1.8pt}c@{}}
\toprule
& \multicolumn{6}{c}{\textbf{Readout configuration}}
& \multicolumn{2}{c}{\textbf{250 ns}}
& \multicolumn{2}{c}{\textbf{500 ns}}
& \multicolumn{2}{c}{\textbf{1000 ns}}\\
\cmidrule(lr){2-7}\cmidrule(lr){8-9}\cmidrule(lr){10-11}\cmidrule(l){12-13}
\textbf{Design} & ADC & Demod. & QMF & RMF & EMF & NN & $G_5$ & $G_4$ & $G_5$ & $G_4$ & $G_5$ & $G_4$\\
\midrule
Reference & 14 bits & FP32 & FP32 & FP32 & FP32 & FP32
& \raScore{Ref}{81.121} & \raScore{Ref}{85.299}
& \raScore{Ref}{89.164} & \raScore{Ref}{94.245}
& \raScore{Ref}{91.072} & \raScore{Ref}{95.720}\\
\addlinespace[1.5pt]
Rescale ADC & \textbf{6 bits} & FP32 & FP32 & FP32 & FP32 & FP32
& \raScore{A}{81.050} & \raScore{A}{85.234}
& \raScore{A}{89.104} & \raScore{A}{94.188}
& \raScore{A}{91.036} & \raScore{A}{95.703}\\
Rescale Demod. (frozen) & 6 bits & \textbf{D6.1} & FP32 & FP32 & FP32 & FP32
& \raScore{D}{80.438} & \raScore{D}{84.749}
& \raScore{D}{88.381} & \raScore{D}{93.608}
& \raScore{D}{90.147} & \raScore{C}{95.255}\\
Rescale Demod. (\textbf{retuned}) & 6 bits & \textbf{D6.1} & FP32 & FP32 & FP32 & FP32
& \raScore{C}{80.831} & \raScore{C}{85.010}
& \raScore{B}{88.972} & \raScore{B}{94.098}
& \raScore{B}{90.934} & \raScore{A}{95.656}\\
Rescale MFs (\textbf{retuned}) & 6 bits & D6.1 & \textbf{5 bits} & \textbf{4 bits} & \textbf{4 bits} & FP32
& \raScore{C}{80.813} & \raScore{C}{84.996}
& \raScore{B}{88.961} & \raScore{B}{94.092}
& \raScore{B}{90.910} & \raScore{A}{95.640}\\
\textbf{RESQALE (\textbf{retuned})} & 6 bits & D6.1 & 5 bits & 4 bits & 4 bits & \textbf{INT8}
& \raScore{C}{\textbf{80.814}} & \raScore{C}{\textbf{84.994}}
& \raScore{B}{\textbf{88.976}} & \raScore{B}{\textbf{94.103}}
& \raScore{B}{\textbf{90.928}} & \raScore{A}{\textbf{95.659}}\\
\midrule
4-bit QMF variant (\textbf{retuned})  & 6 bits & D6.1 & \textbf{4 bits} & 4 bits & 4 bits & INT8
& \raScore{C}{80.812} & \raScore{C}{84.997}
& \raScore{B}{88.963} & \raScore{B}{94.095}
& \raScore{B}{90.919} & \raScore{A}{95.654}\\
4-bit ADC variant (\textbf{retuned}) & \textbf{4 bits} & \textbf{D4.1} & 5 bits & 4 bits & 4 bits & INT8
& \raScore{D}{79.900} & \raScore{D}{84.056}
& \raScore{D}{88.384} & \raScore{D}{93.648}
& \raScore{D}{90.548} & \raScore{B}{95.486}\\
\bottomrule
\end{tabular*}\par
\vspace{3pt}
\makebox[\linewidth]{\textbf{Loss from each column's reference (percentage points)}\hfill
\raKey{A}{$\leq 0.10$}\hfill \raKey{B}{$>0.10$ to $0.25$}\hfill
\raKey{C}{$>0.25$ to $0.50$}\hfill \raKey{D}{$>0.50$}}
\end{table*}

\subsection{RESQALE Design}
Most prior works, including our reference design, focus on lightweight classifiers and ignore the cost of demodulation and the ADC. To reduce these costs, we ask a simple question. 

\begin{center}
\emph{
How much precision does each stage of the readout pipeline need to preserve readout accuracy?
} 
\end{center}

We exploit the properties of each stage to reduce its precision 
and simplify its hardware implementation. Table~\ref{tab:stages} tracks how we progressively reduce precision from the
reference design down to RESQALE. Each step builds on the prior retuned design,
aside from \emph{Rescale Demod.\ (frozen)}, which omits retuning, 
and the final two rows, which independently modify RESQALE. 
Unless marked frozen, every design is retuned 
(with QAT for quantized MFs/NNs) at its target precision. 
Reported accuracies are geometric means over all qubits $(G_5)$ or excluding Q2 $(G_4)$, 
averaged over three random seeds. All quantized designs use fixed-point arithmetic.
Cell colors indicate cumulative loss relative to each column's reference.

\textbf{ADC.}
Readout relies on integrating many samples to distinguish
the two qubit states. Later, in demodulation, contributions
from the selected tone add coherently, while quantization
errors can partially cancel~\cite{kester_quantization}.
This allows us to tolerate lower precision in individual samples.

We evaluate the rescaled 6-bit ADC by retaining the six most significant bits of each 14-bit ADC
sample, reducing the data rate by 57\% without changing the sampling rate. 
Truncation induces a $-$½ LSB bias, which is removed 
prior to the actual mixing (Eq.~\ref{eq:mix}) by subtracting 
a calibrated offset (in simulation, the training-set mean).
Scaling down from 14 to 6 bits (\emph{Rescale ADC} row of Table~\ref{tab:stages})
lowers $G_5$ by just 0.036 pp at \ns{1000}.

We can further reduce ADC precision (last row) at a higher accuracy cost. 
The minimum bit precision may vary with each chip’s integrated SNR and baseline fidelity. 
Our evaluations assume near-full-scale utilization and more closely reflect 
the effective number of bits (ENOB) than nominal ADC resolution.

\textbf{Demodulation.}
Reference demodulation uses FP32 arithmetic to rotate each I/Q
sample and align the contributions from the selected tone.
However, these contributions reinforce one another even
with approximate rotations. 
We exploit this tolerance by rounding the sine and cosine factors in
Eq.~\ref{eq:mix} to $0$, $\pm$½, or $\pm1$. This allows us to 
replace all four multiplications (per sample; see Eq.~\ref{eq:mix}) with bit shifts and sign flips.

Our D$a.f$ format retains all $a$ ADC bits and uses $f$ fractional bits 
for the sine and cosine factors, mean subtraction, and I/Q gain correction
(the latter of which rounds to 1 for $f=$~1). 
We allow intermediate results to grow in width to preserve precision. 
With D6.1, each demodulated I/Q component fits in 10 signed bits. 
Accumulating 25 samples per \ns{50} bin requires up to 5 additional bits.
We store each sum in 16 bits and absorb the averaging factor into the filter coefficients.
Together, these changes reduce $G_5$ by 0.102\,pp at \ns{1000}
$($\emph{Rescale Demod. (retuned)}, compared to \textit{Rescale ADC}\;\!$)$, 
the largest stage-to-stage retuned accuracy loss from the reference to RESQALE.

\textbf{Temporal filtering.}
The MFs used before our NN assign relative weights to 
each time bin. Quantizing them too aggressively can
reduce state separation by assigning the same weight 
to bins that actually provide different information, 
or rounding smaller weights to zero.

RESQALE quantizes each filter independently, using 
a 5-bit QMF, 4-bit RMF, and 4-bit EMF.
The MFs multiply the 16-bit demodulated bin sums
by the 4--5-bit MF coefficients, summing the products in 32-bit accumulators.
At \ns{1000}, this reduces $G_5$ by 0.024\,pp
(Table~\ref{tab:stages}, \emph{Rescale MFs}). Reducing QMF precision to 4 bits lowers $G_5$ by at
most 0.013\,pp across all three durations.

\textbf{Classification.}
The classifier determines the qubit state by comparing
its two outputs. When these outputs are sufficiently far
apart, small rounding errors do not change the decision.
We retain the architecture of all five NNs
and replace FP32 inputs, weights, and hidden activations
with INT8 values, while accumulating products in 32 bits.

Quantizing the NN to INT8 barely changes $G_5$. 
Interestingly, nearly all the accuracy loss occurs in the ADC and demodulation stages;
the combined impact of MF and NN quantization is a negligible 0.006\,pp drop.
The complete \textbf{RESQALE} design achieves \textbf{90.928\%}
at \ns{1000}, just 0.144\,pp below the reference.%

\begin{figure}[!ht]
\centering
\includegraphics[width=\columnwidth]{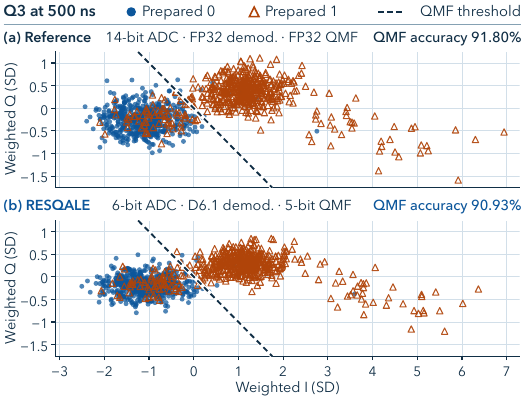}
\caption{
Q3 state separation hardly changes at reduced precision.
Both panels show the same 1024-shot subset at \ns{500} (512 per state).
Each axis is centered on its training mean and scaled by the pooled
in-state standard deviation of the training QMF scores.
The threshold lies midway between the two state means.
QMF accuracy uses all 1.12M test shots for one training seed.
}
\label{fig:separation}
\end{figure}

Figure~\ref{fig:separation} illustrates how well RESQALE
preserves state separation. At 500\,ns, the reference and RESQALE QMF thresholds
classify 91.80\% and 90.93\% of Q3 test shots correctly,
and agree on 98.62\% of shots. 
Using the full NNs on the same shots with all 15 MF scores,
Q3 accuracy reaches 93.52\% and 93.44\%, respectively.

\textbf{Quantization-aware training.} 
To help the MFs and NNs adapt to rounding errors, we
simulate their target precision during each forward pass. 
During backpropagation, we use a straight-through
estimator to pass gradients through rounding.
For each MF, we select the smallest power-of-two 
quantization step that covers its initial weight range.
For each NN layer, the weight quantization step is
$1/127$th of the absolute maximum of the weights.
We initialize input and hidden activation ranges from
the 99.999th percentile of their absolute training values
and refine them alongside the weights.

\textbf{Joint retuning.}
Reducing precision at one stage changes the inputs to
subsequent stages. For example, rounding demodulation
coefficients changes the I/Q trajectories. We therefore
retune the MFs and NNs together. For each configuration,
we use training traces processed at the selected precision
to initialize the MFs and normalize their scores.
Following Section~II-A, we first train the NNs with
fixed MFs and then jointly refine both.

\textit{How much does this help?}
At \ns{1000}, switching to 6-bit ADCs and D6.1 demodulation
without retuning reduces $G_5$ from 91.072\% to 90.147\%,
a loss of 0.93\,pp. Jointly retuning the MFs and NNs
on the reduced-precision traces 
raises $G_5$ to 90.934\%. This recovers most of the lost
accuracy, leaving a gap of just 0.14\,pp relative to the
reference. 

\textbf{Shorter readout is sensitive to quantization.}
Table~\ref{tab:stages} shows that the accuracy gap between
RESQALE and the reference grows as we shorten the readout duration.
To understand this, consider how the readout signal accumulates over time. 
At \ns{1000}, each MF combines 20 bins, versus only 5 bins at \ns{250}.
Shorter readout leaves less time for the signal to accumulate
and fewer opportunities for noise and rounding errors to cancel.
This effect is most pronounced in demodulation, which accounts for
the largest accuracy loss at every duration: 
from 0.102\,pp at \ns{1000} to 0.219\,pp at \ns{250}.

\section{Impact on Readout Crosstalk}
\label{sec:results}
When qubits share a readout feedline, the state of one
qubit can influence how the controller reads another.
We measure this dependence using cross-fidelity~\cite{dnn}.
For $i\ne j$,
\begin{equation}
F_{ij}=P(\hat{s}_i=1\mid s_j=1)-P(\hat{s}_i=1\mid s_j=0).
\end{equation}
$F_{ij}$ measures how much preparing qubit $j$ in $1$
instead of $0$ changes the probability of reporting
qubit $i$ as $1$. For each of the 20 ordered qubit
pairs, we average $\cf$ over three training seeds.
Table~\ref{tab:cf} reports the mean and peak across pairs.

\vspace{0.03in}

\textbf{Retuning and recalibration reduce crosstalk.}
Reducing demodulation precision can change how much
of each qubit's signal leaks into other channels.
To compensate, we jointly retune the MFs and NNs on
the quantized traces. We then use cross-fidelity
measurements from the training set to adjust each NN's
first-layer weights and biases before freezing the model.
At \ns{500}, with 6-bit ADCs, D6.1 demodulation, 
and FP32 MFs and NNs, 
these steps reduce mean crosstalk from 0.603\% to
0.178\% and peak crosstalk from 4.639\% to 0.510\%.

\vspace{0.03in}

\textbf{How much crosstalk remains?}
Across the three readout durations, RESQALE increases
mean crosstalk by 0.040--0.089\,pp relative to the
reference. Reducing ADC precision further from 6 bits
down to 4 bits changes the mean by at most 0.056\,pp.
The reduction to 4 bits increases peak crosstalk at 
\ns{250} and \ns{500}, but decreases it at \ns{1000}.

\vspace{0.03in}

\textbf{Different stages affect different qubit pairs.}
At \ns{500}, switching from FP32 to D6.1 demodulation
and retuning increases Q4's influence on Q2 by 0.181\,pp,
but Q5's by only 0.028\,pp. Quantizing the NNs to INT8
reverses this pattern: Q5's influence on Q2 increases
by 0.305\,pp, while Q4's decreases by 0.023\,pp.
Designers should therefore check individual qubit pairs
as they reduce precision at each stage.

\begin{table}[!bth]
\centering
\caption{Readout crosstalk (\%) over all ordered pairs. Lower is better.}
\label{tab:cf}
\footnotesize
\setlength{\tabcolsep}{2pt}
\renewcommand{\arraystretch}{1.14}
\begin{tabular*}{\linewidth}{@{\extracolsep{\fill}}lrrrr@{}}
\toprule
& \multicolumn{2}{c}{Mean $\cf$} & \multicolumn{2}{c}{Peak $\cf$}\\
\cmidrule(lr){2-3}\cmidrule(lr){4-5}
Duration & Reference & RESQALE & Reference & RESQALE\\
\midrule
250 ns   & 0.238 & 0.327 & 0.591 & 0.592\\
500 ns   & 0.160 & 0.218 & 0.487 & 0.653\\
1000 ns  & 0.165 & 0.205 & 0.457 & 0.703\\
\bottomrule
\end{tabular*}
\end{table}

\section{Hardware Resource Savings}
\label{sec:hardware}

The readout pipeline is a key component of a qubit
controller. Reducing its hardware footprint enables 
scalability on existing FPGAs and for future cryogenic controllers,
which have a limited cooling budget in the cryostat~\cite{dirac}.

With 500~MSa/s ADCs, a 250~MHz FPGA processes two I/Q pairs per clock cycle. 
Truncating 14-bit ADCs to 6~bits cuts ADC data rate from 56 to 24~bits per cycle, 
alleviating the high-rate processing issue identified in~\cite{dirac}.

Demodulating five tones (Eq.~1) requires 40~multiplies/cycle: 5000 per
\ns{500} shot (Fig.~1) and 10\,000 at \ns{1000}. D6.1 demodulation replaces 
all of these with bit-shifts and sign flips.
Unlike DIRAC's fixed per-qubit analog mixers~\cite{dirac}, 
RESQALE maintains full digital programmability, 
permitting IF retuning.

Only low-rate arithmetic remains: at \ns{1000}, 15~MFs (20$\times$ 50-ns
bins each) use 600$\times$ 4--5-bit multiplies and five NNs evaluate 660 INT8 weights.
These 600 MF coefficients and 660 NN weights occupy 7\,880
bits in RESQALE---down 80.5\% from the 40\,320-bit FP32 reference and
60.9\% from a practical 16-bit FxP FPGA implementation. 
RESQALE also stores 100 32-bit constants for score normalization, 
scaling, biases, and decision thresholds; 
adding these and comparing to the reference (with its 60 FP32 biases), RESQALE reduces 
total MF and NN storage from 42\,240 to 11\,080 bits (73.8\%).

\section{Conclusion}
We show that superconducting qubit readout can use lower precision for the ADC and signal processing 
without significantly increasing inaccuracy or crosstalk. Our design, RESQALE, cuts ADC data rate by 57\%, stores up to 73\% fewer bits for filtering and classification, and entirely replaces demodulation multiplications with bit-shifts and sign flips. Accuracy decreases by 0.14--0.31~pp depending on readout duration, so ADC and demodulator precision should be co-designed with readout duration, SNR, and fidelity.

\section*{Acknowledgments}
We thank Satvik Maurya and Benjamin Lienhard for their input. 
OpenAI Codex and Google Gemini assisted with simulation code, data analysis, figures, drafting, and review.

\end{document}